%% file: main.tex
\documentclass[twocolumn]{aastex701}

\usepackage{xcolor}
\usepackage{textgreek}
\usepackage[utf8]{inputenc}
\usepackage[english]{babel}

\usepackage{hyperref}
\usepackage{verbatim}
\usepackage[normalem]{ulem}
\usepackage{orcidlink}
\usepackage{soul}
\usepackage{graphicx}
\usepackage{amsmath}

\graphicspath{ {./figs/} }

\definecolor{katiecolor}{HTML}{C026D3}
\definecolor{davidcolor}{HTML}{007BFF}
\definecolor{astridcolor}{HTML}{F07800}
\definecolor{finalizesabcolor}{HTML}{00B894}
\definecolor{sabrinacolor}{HTML}{BE123C}
\definecolor{rubincolor}{HTML}{166534}

\AddToHook{env/thebibliography/begin}{%
    \baselineskip=13pt\relax
    \bibskip=0pt\relax
}

\ifdefined\DeclareUnicodeCharacter
  \DeclareUnicodeCharacter{00D7}{\ensuremath{\times}}
  \DeclareUnicodeCharacter{207B}{\ensuremath{^{-}}}
  \DeclareUnicodeCharacter{2077}{\ensuremath{^{7}}}
  \DeclareUnicodeCharacter{2272}{\ensuremath{\lesssim}}
\fi

\input{final_numbers}
\begin{document}

\title{Rubin and Roman's First View of Little Red Dot Candidates at $z \lesssim 1$}

\author[0000-0002-4064-7883]{Sabrina Marcelo}
\affiliation{McWilliams Center for Cosmology and Astrophysics, Department of Physics, Carnegie Mellon University, Pittsburgh, PA 15213, USA}
\email{smarcelo@andrew.cmu.edu}

\author[0000-0002-4449-9152]{Katie Auchettl}
\affiliation{School of Physics, The University of Melbourne, Parkville, VIC 3010, Australia}
\email{katie.auchettl@unimelb.edu.au}

\author[0000-0002-6462-5734]{Tiziana Di Matteo}
\affiliation{McWilliams Center for Cosmology and Astrophysics,
Department of Physics, Carnegie Mellon University, Pittsburgh, PA 15213, USA}
\email{tiziana@phys.cmu.edu}

\author[0000-0002-4739-046X]{Mithi A. C. de los Reyes}
\affiliation{Department of Physics \& Astronomy, Amherst College, 6 East Drive, Amherst, MA 01002, USA}
\email{mdelosreyes@amherst.edu}

\author[0000-0002-9140-3950]{Fatemeh Hafezianzadeh}
\affiliation{McWilliams Center for Cosmology and Astrophysics,
Department of Physics, Carnegie Mellon University, Pittsburgh, PA 15213, USA}
\email{fhafezia@andrew.cmu.edu}

\author[0009-0006-7511-0329]{Patrick LaChance}
\affiliation{School of Physics and Astronomy, University of Southampton,
Highfield, Southampton SO17 1BJ, UK}
\email{P.Lachance@soton.ac.uk}

\author[0000-0003-0697-2583]{Rupert A. C. Croft}
\affiliation{McWilliams Center for Cosmology and Astrophysics,
Department of Physics, Carnegie Mellon University, Pittsburgh, PA 15213, USA}
\email{rcroft@cmu.edu}

\author{Claire McKee}
\affiliation{School of Physics, The University of Melbourne, Parkville, VIC 3010, Australia}
\email{cemckee@student.unimelb.edu.au}

\author[0000-0002-3475-7648]{Gourav Khullar}
\affiliation{Department of Astronomy, University of Washington, Seattle, WA 98195, USA}
\email{gkhullar@uw.edu}

\author[orcid=0000-0002-5816-4660]{Shun Hatano}
\affiliation{National Astronomical Observatory of Japan,
2-21-1 Osawa, Mitaka, Tokyo 181-8588, Japan}
\affiliation{Department of Astronomical Science,
The Graduate University for Advanced Studies, SOKENDAI,
2-21-1 Osawa, Mitaka, Tokyo 181-8588, Japan}
\email{shun.hatano@grad.nao.ac.jp}

\begin{abstract}
The abundance of Little Red Dots (LRDs) at $z\lesssim1$ is crucial for testing their formation scenarios and evolution from higher-$z$, but this regime remains poorly explored. We use six-band ($ugrizy$) Vera C. Rubin Observatory Data Preview 2 (DP2) photometry across $\sim1500\,\mathrm{deg}^2$ to perform the widest photometric search for low-$z$ LRD-like sources to date. We fit each source's photometry within its photometric redshift interval using empirical JWST/NIRSpec LRD spectra alongside stellar, galaxy, and AGN templates, and use Gaia DR4 to remove astrometrically identified stars. We identify \LRDNWide{} compact candidates across the full footprint and \LRDNCore{} candidates within a more uniform $76.1\,\mathrm{deg}^2$ high-latitude region with best fitting LRD template redshifts of $0.45 \leq z_{\rm LRD} < 1.05$. In mock Rubin observations of the ASTRID simulation, no ordinary galaxies brighter than $i = 22.5$~mag satisfy our selection, indicating strong rejection of some bright galaxy contaminants. In Roman commissioning imaging of 20 Rubin-compact candidates with measurable morphologies, 14 show extended emission while 6 remain unresolved. From the Rubin search, we derive an upper bound on the number density of LRDs recovered by our selection. If contamination dominates over selection incompleteness, this value may provide a preliminary upper estimate of the lower-$z$ LRD abundance. This analysis yields promising targets for spectroscopic follow-up and demonstrates both the potential and current limitations of pairing Rubin's wide-area discovery with Roman's high angular resolution.
\end{abstract}


\section{Introduction}
\label{sec:intro}
Little Red Dots (LRDs) are a mysterious population of high-redshift ($z \gtrsim 4$), compact ($\lesssim 1\,$kpc) sources discovered by the James Webb Space Telescope (JWST), characterized by V-shaped rest-frame UV-to-optical continua, broad Balmer emission lines \citep{labbe2024unambiguousagnbalmerbreak, 2024ApJ...963..129M}, and frequent P-Cygni profiles \citep{rusakov2025jwstslittlereddots, 2026Natur.656..329N}. They are largely X-ray and radio quiet \citep{akins2024cosmosweboverabundancephysicalnature, 2024ApJ...969L..18A, 2025ApJ...986..130G} with debated optical variability \citep{burkeTooQuietComfort2025, zhangLittleRedDot2025, 2026arXiv260425991L}. While their broad lines imply black hole masses $\gtrsim 10^5\,M_\odot$ \citep{kocevski2025risefaintredagn}---possibly overestimated if broadened by electron scattering \citep{rusakov2025jwstslittlereddots, sneppen2026insidecocooncomprehensiveexplanation}---the physical  sources powering LRDs remain uncertain. Many models use accreting black holes enshrouded in dense gas, spectrally resembling those predicted for direct collapse black holes \citep{jeon2025littlereddotsprogenitors, fei2025glimpseintermediatemassblack, 2025A&A...701A.168D, wang2026waterabsorptionconfirmscool, pacucci2026littlereddotsdirect}. Scenarios in which the observed emission is predominantly stellar in origin have also been proposed, including those invoking dense stellar clusters or supermassive stars \citep{2024ApJ...977L..13B, chisholm2026littlereddotsglobular, kokorev2026ashessupermassivestarsglobular, tang2026spursultradeepviewinside}.

\begin{figure*}
    \centering
    \includegraphics[width=\linewidth]{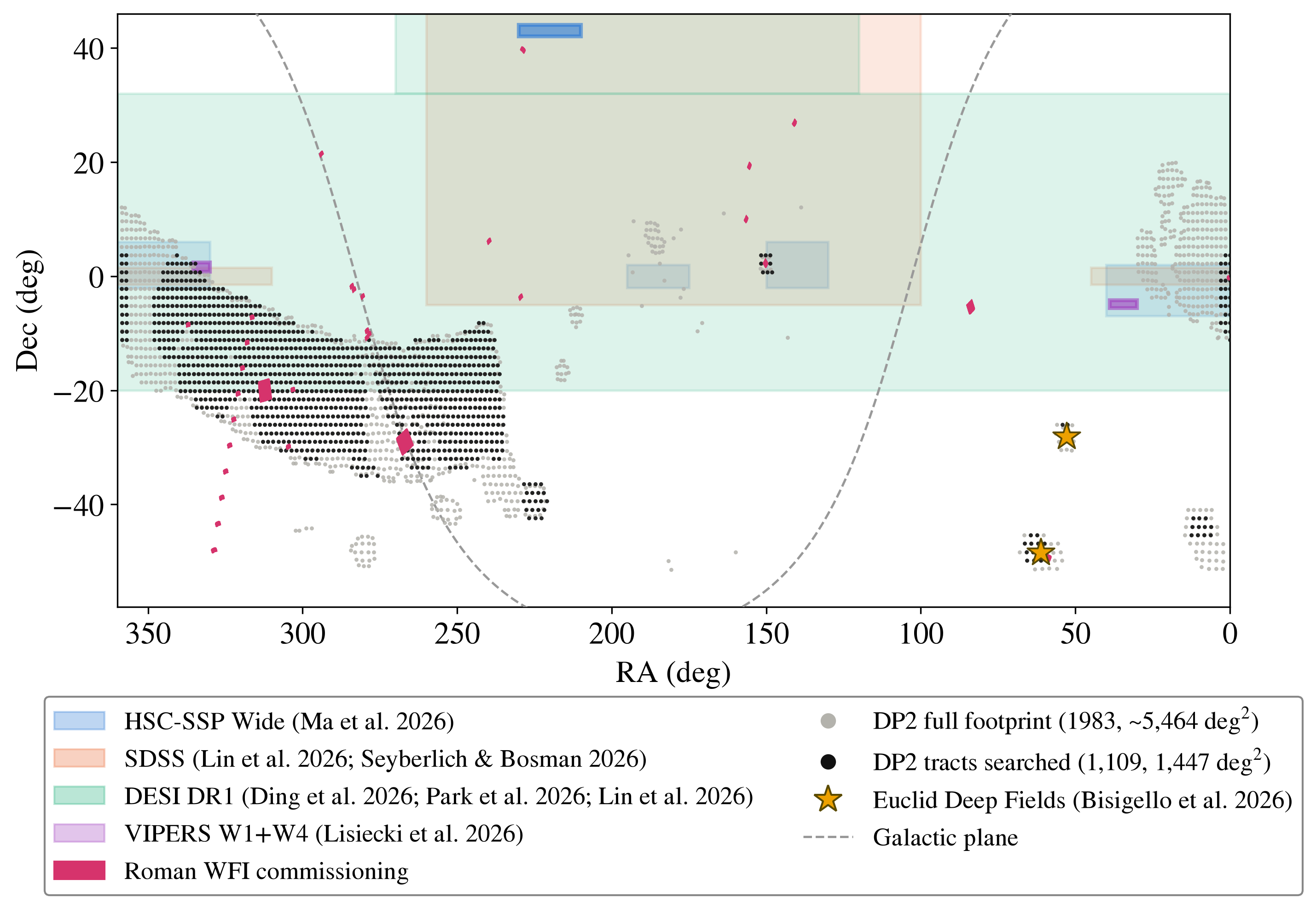}
    \caption{Sky coverage of Early Rubin DP2 compared with previous lower-redshift LRD searches. Gray points show the full Early DP2 footprint, and black points show the 1,109 six band tracts with RAIL redshifts searched in this work ($1{,}447~\mathrm{deg}^{2}$ of searched sky). Shaded regions show the approximate footprints of previous searches using HSC-SSP (blue, \citealt{2026ApJ..1000...59M}), SDSS (orange, \citealt{2025arXiv250710659L,seyberlich2026didlittlereddots}), DESI DR1 spectroscopy (green, \citealt{Ding_2026, park2026newsamplelittlered,lin2026lrds2lowredshiftlittlered}), and VIPERS (purple, \citealt{2026arXiv260910319L}). Gold stars mark the Euclid Deep Fields of the Euclid Q1 LRD search \citep{euclidcollaboration2025euclidquickdatarelease}. Pink-red polygons show the footprints of the public Roman WFI commissioning images. The dashed gray curve is the Galactic plane. The DESI and SDSS searches are wider but are limited to objects with spectroscopy and thus are lower limits.}
    \label{fig:LSST_tracts}
\end{figure*}

Tracing the abundance of LRDs from high to low-$z$ provides a complementary test of their proposed formation and evolutionary scenarios. A significant population of low-$z$ analogs would suggest that the physical conditions required to produce an LRD V-shaped spectra likely recur or even persist towards present day. Conversely, a sharp decline in abundance could reflect changes in the prevalence of these conditions or the duration of the observable LRD phase and multiple sub-populations. At $z \gtrsim 4$, LRDs have abundances of $10^{-5}$--$10^{-4}~\mathrm{cMpc^{-3}}$ \citep{2024ApJ...963..129M, akins2024cosmosweboverabundancephysicalnature, 2024ApJ...968...38K, kocevski2025risefaintredagn}, declining to $\sim 10^{-5.7}$--$10^{-5.3}~\mathrm{cMpc^{-3}}$ at $z \sim 2$--$4$ \citep{2026ApJ..1000...59M, kapoor2026littlereddotsz2}, or $6.8 \times 10^{-7}~\mathrm{cMpc^{-3}}$ with spectroscopic confirmation in \citet{ma2025luminouslittlereddots, ma2026littlereddotscosmic}. As shown in Figure \ref{fig:LSST_tracts} for $z \lesssim 1$, where the rest-frame UV--optical continuum shifts into ground-based optical bands, local analogs have been identified in surveys such as SDSS, DESI, and VIPERS \citep{lin2024discoverylocalanalogsjwsts, 2025arXiv250710659L, seyberlich2026didlittlereddots, Ding_2026, park2026newsamplelittlered, lin2026lrds2lowredshiftlittlered, 2026ApJ..1009..220C} with varying X-ray detections \citep{chen2026localanalogslittlered}. Existing $z \lesssim 2$ abundance measurements remain in disagreement. VIPERS gives $\sim 10^{-7}~\mathrm{cMpc^{-3}}$ over $0.5 \le z < 2$ \citep{2026arXiv260910319L}, DESI yields only spectroscopic lower limits \citep{park2026newsamplelittlered, lin2026lrds2lowredshiftlittlered}, and a photometric \textit{Euclid} Q1 search over $\approx 63~\mathrm{deg}^2$ finds densities peaking at $z = 1.5$--$2.5$ before dropping toward lower redshift \citep{euclidcollaboration2025euclidquickdatarelease}. Measuring the $z \lesssim 1$ abundance definitively over a large area is only now becoming possible with wide field survey telescopes with initial data releases.

The Vera C. Rubin Observatory \citep{2019ApJ...873..111I} provides ($ugrizy$; $320$--$1050\,$nm) optical imaging suited to this regime. Rubin's six band optical imaging enables a wide-area search for low-$z$ sources whose rest frame UV to optical spectral shapes resemble those of high-$z$ LRDs. Whether these spectral similarities reflect a common physical origin, and how spectral characteristics of LRDs might evolve across cosmic time, remain open questions. Using Early Data Preview~2 \citep[EDP2;][]{10.71929/rubin/3382528, RTN-115}---the first LSSTCam release providing deep coadds and catalogs across $\sim 3{,}000~\mathrm{deg}^2$---we perform the widest deep photometric search for $z \lesssim 1$ LRDs to date over $\sim 1500~\mathrm{deg}^2$ of six band imaging. We also compute raw number densities across $0.45 \le z < 1.05$ in 37 complete high-latitude tracts ($76.135~\mathrm{deg}^2$, $|b| > 30^\circ$) to avoid Milky Way stellar contamination. Because photometric selections suffer heavy contamination from emission-line galaxies and cool stars \citep{Langeroodi_2023, kocevski2025risefaintredagn, ma2025luminouslittlereddots}, we replace standard color-color cuts with six band empirical template fitting, excise stellar contaminants, evaluate galaxy contamination with \texttt{synthesizer} \citep{roper2025synthesizersyntheticobservablesmodern, lovell2025synthesizersoftwarepackagesynthetic} mock observations of the ASTRID simulation \citep{Ni_2022, hafezianzadeh2026galaxyluminosityfunctionsastrid}, and cross match overlapping Nancy Grace Roman Space Telescope commissioning data.

All distances, volumes, and number densities assume a flat $\Lambda$CDM cosmology with $h = 0.6774$, $\Omega_m = 0.3089$, $\Omega_\Lambda = 0.6911$ and $\Omega_b = 0.0486$, the cosmology of ASTRID \citep{Bird_2022}, for both the Rubin observations and the simulation. Densities are in comoving $\mathrm{Mpc}^{-3}$. Literature densities are quoted in their published cosmologies.

\section{Rubin Photometric Selection}
\label{sec:obs:methods}
\begin{figure}
    \centering
    \includegraphics[width=\linewidth]{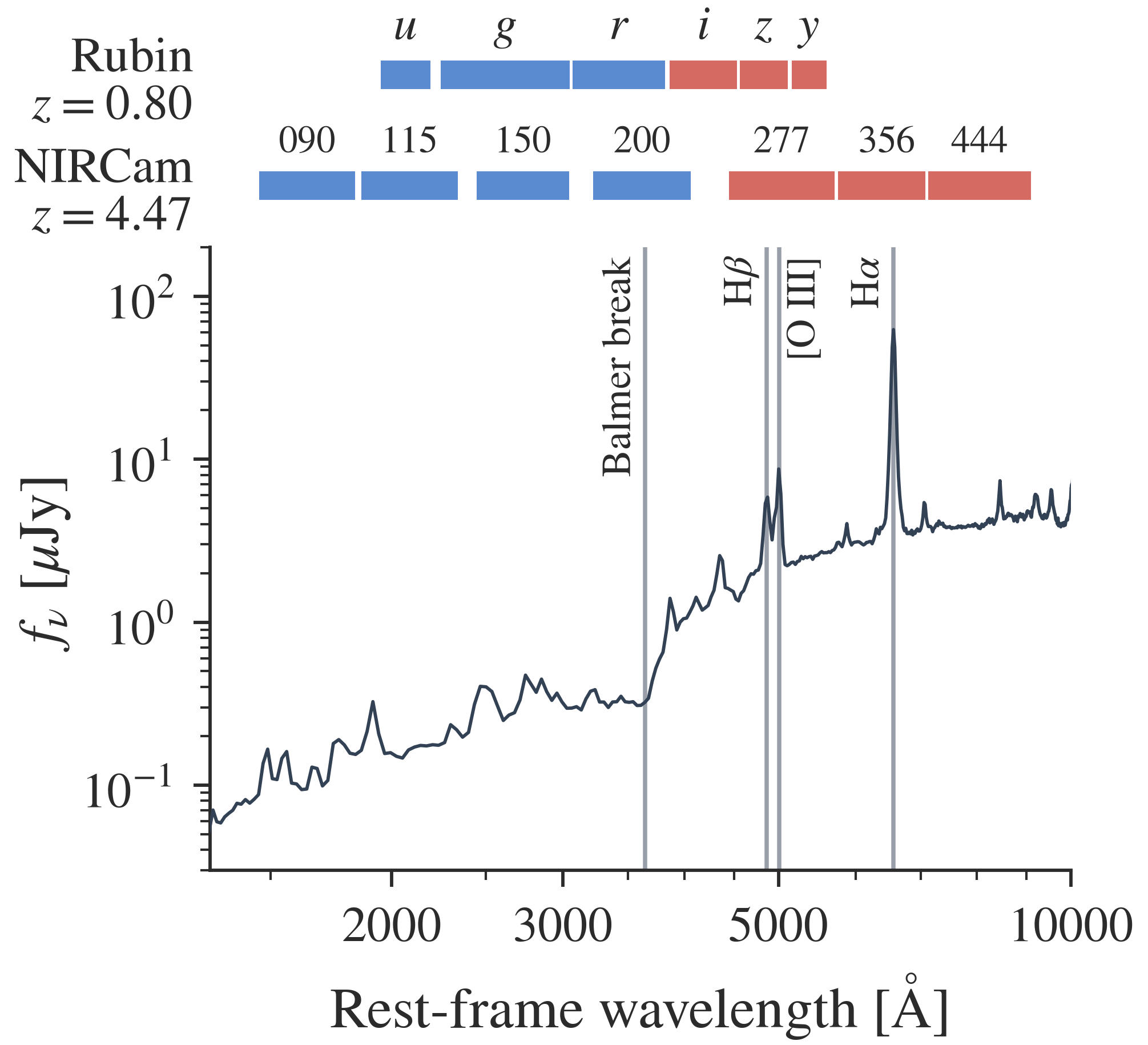}
    \caption{Rest-frame coverage of both the Rubin and NIRCam bands for the LRD A2744-45924 \citep{labbe2024unambiguousagnbalmerbreak}. The Rubin bands most similarly probe the NIRCam filters rest-frame coverage around $z = 0.8$. The black curve is the rest-frame spectrum, and the colored bars show the bands on the UV (blue) and optical (red) side of the Balmer break (gray dashed line). This figure also shows the effects of emission-line boosting (H$\beta$, $\rm [OIII]$, and H$\alpha$ in dashed lines) in certain bands, which makes color-color selection especially difficult.}
    \label{fig:bands}
\end{figure}

Existing constraints on the abundance of low-$z$ LRDs are often based on spectroscopically selected samples, whose incompleteness complicates direct comparisons with photometrically selected high-$z$ populations. To place measurements of LRD number densities across cosmic time on a more comparable footing, we adopt a uniform photometric selection at $z \lesssim 1$ that mirrors those employed at high-$z$. At $0.5 \lesssim z \lesssim 1.25$, the Balmer break ($\lambda_{\rm rest} \approx 3646$\,\AA) falls within the Rubin $r$ or $i$ bands, allowing at least two filters to sample each side of the rest-frame UV--optical continuum as seen in Figure~\ref{fig:bands}. Requiring detections in all six bands provides a consistent basis for template comparison while also imposing a color and redshift dependent selection.

\subsection{Parent Sample and Redshifts} We search 1,109 Early DP2 tracts\footnote{Rubin data are processed on a fixed grid of sky tiles called \emph{tracts} ($\sim 1.66^\circ$ on a side), each composed of 100 overlapping patches \citep{10.71929/rubin/3382557}.} ($\sim 1{,}447~\mathrm{deg}^2$, Figure~\ref{fig:LSST_tracts}) that have six band coadds and LSDB Redshift
Assessment Infrastructure Layers (RAIL) photometric redshifts \citep{RAIL_2026, RAIL_DP1, osti_3484518}. Sources enter our parent sample if they lie at $|b| \ge 5^\circ$, have $1''$ Gaussian aperture and PSF (GAaP) photometry with $\mathrm{S/N} \ge 3$ in all six bands, and pass basic quality cuts. This  yields approximately 75.5 million sources with median $5\sigma$ depths of $u = 23.9$, $g = 24.7$, $r = 24.4$, $i = 24.0$, $z = 23.4$, and $y = 22.3~\mathrm{mag}$. Fluxes are corrected for Milky Way extinction using SFD98 $E(B-V)$ and SF11 LSST coefficients \citep{1998ApJ...500..525S, 2011ApJ...737..103S}. To compute clean number densities away from the Galactic plane, we restrict our final raw number densities to 37 complete high-latitude tracts ($|b| > 30^\circ$, $76.1~\mathrm{deg}^2$). During template fitting, each source's redshift is restricted to the central 95\% interval of its RAIL FlexZBoost $p(z|\mathbf{x})$ \citep{izbicki2017convertinghighdimensionalregressionhighdimensional}. Full details of tract selection, quality flags, dereddening, DP2 photometric offsets, and RAIL redshift validation are given in Appendix~\ref{app:rubin_data}.

\subsection{Template Fitting and Sample Definition} \label{sec:vshape} 
\begin{figure*}
    \centering
    \includegraphics[width=\linewidth]{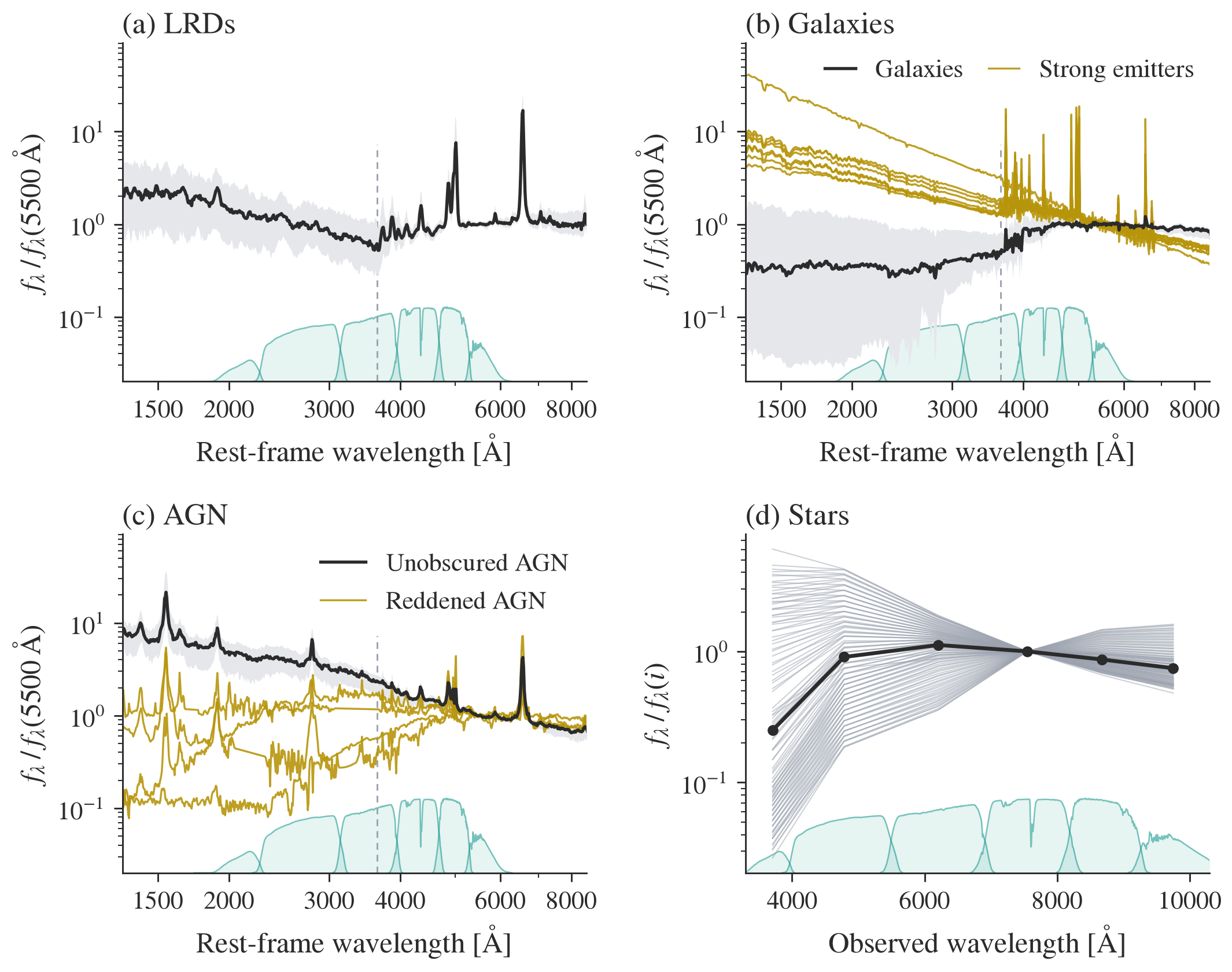}
    \caption{The 331 empirical templates used in our selection
    (Section~\ref{sec:vshape}), comprising (a) LRDs, (b) galaxies (although see Section \ref{sec:obs:methods} for a detailed description),
    (c) AGN, and (d) stars. In panels (a)--(c), black curves and
    gray shading indicate the median and 16th--84th percentile
    range of the normalized rest frame spectra, respectively.
    Strong emission-line galaxies and reddened AGN are shown
    individually in gold and excluded from the corresponding
    medians. The dashed vertical line marks the Balmer limit at
    3646\,\AA. Panel (d) shows individual stellar SEDs (gray)
    and their median (black) in the observed frame.
    Teal curves show the Rubin $ugrizy$ total throughputs,
    shifted to the rest frame at $z=0.75$ (middle of $z$ range explored here) in panels (a)--(c).}
    \label{fig:temps}
\end{figure*}

Rather than applying color-color cuts \citep[e.g.,][]{2024ApJ...964...39G, akins2024cosmosweboverabundancephysicalnature, 2024ApJ...968...38K, kocevski2025risefaintredagn, 2026ApJ..1000...59M}, which are vulnerable to emission-line boosting, we fit every parent source's dereddened, AB-corrected $ugrizy$ photometry against 331 empirical templates in four families. These include 64 JWST/NIRSpec PRISM spectra of confirmed LRDs from \citet{degraff_specs_2026} (requiring $S/N > 10$), which form the basis for our selection. We adopt 129 empirical galaxy templates from
\citet{2014ApJS..212...18B}, including 51 star-forming galaxies,
32 composite SF/AGN, 15 AGN, and 31 unclassified galaxies
according to their BPT classifications. We supplement these
with 33 AGN templates (29 unobscured and four reddened)
from \citet{2019MNRAS.489.3351B}, requiring observational
coverage of more than 70\% of the rest-frame wavelength
interval covered by Rubin. Lastly, we include 105 stellar templates built from Gaia-confirmed DP2 stars \citep{2023A&A...674A...1G} as shown in Figure~\ref{fig:temps} (see also \citealt{weibel2026blackholestarsuniverse} and \citealt{2026arXiv261217552S} for a comparison of competing LRD and contaminant models). For each object, we fit every template in the library (LRD, galaxy, AGN and stellar alike) in the same way. We minimize $\chi^2$ over the six Rubin fluxes by fitting a single non-negative normalization, leaving $\nu = 5$ degrees of freedom, and add 5\% of the measured flux in quadrature to each uncertainty to account for calibration uncertainties and template mismatch. LRD, galaxy, and AGN templates are evaluated only within each source's central 95\% FlexZBoost photo-$z$ interval (LRD models span $0.30 \le z \le 1.10$ and galaxy and AGN models $0.02 \le z \le 3.0$), while stellar templates are evaluated at $z = 0$ for every source. We adopt the redshift of the best-fitting LRD template, $z_{\rm LRD}$, for each selected candidate. Defining
\begin{equation}
\Delta\chi^2 = \min_{F \in \{\rm galaxy,\,AGN,\,star\}} \chi^2_F - \chi^2_{\rm LRD},
\end{equation}
we select candidates satisfying
\begin{equation}
\chi^2_{\rm LRD}/\nu < 3 \qquad \mathrm{and} \qquad \Delta\chi^2 > 9,
\label{eq:selection}
\end{equation}
within $0.45 \le z_{\rm LRD} < 1.05$. For six photometric bands and one free normalization, we adopt $\nu = 5$ nominal degrees of freedom. Our requirement $\chi^2_{\rm LRD}/\nu < 3$ corresponds to $\chi^2_{\rm LRD} < 15$, approximately the 99th percentile of the $\chi^2$ distribution for five degrees of freedom. Assuming Gaussian photometric uncertainties, our
requirement $\Delta\chi^2 > 9$ corresponds to a likelihood
ratio of $>e^{9/2} \approx 90$ in favor of the best-fitting
LRD template over the best-fitting galaxy, AGN, or stellar
template. Lowering the threshold to $\Delta\chi^2 > 8$ enlarges the sample by \LRDDchiEightChangePct{}\%, and raising it to $\Delta\chi^2 > 10$ shrinks it by \LRDDchiTenChangePct{}\%\footnote{Figure \ref{fig:density} shows the range across $\Delta\chi^2 = 3-25$ for a magnitude limited sample ($i < 22.5$).}. Candidates whose nearest Gaia DR4 source \citep{gaiacollaboration2026gaiadatarelease4} lies within $1''$ and has a parallax or proper motion detected at more than $5\sigma$, or that have flagged $r$- or $i$-band footprint pixels are removed. No other catalog is used to remove candidates. We further require sources to be classified as unresolved in Rubin imaging (\texttt{refExtendedness} $= 0$) to define our fiducial sample. At $0.5 \lesssim z \lesssim 1$, a typical Rubin PSF FWHM of $1.1''$ corresponds to
$\sim7$--$9$~physical kpc, allowing intrinsically extended
galaxies to enter our compact sample. This Rubin binary
morphological classifier identifies sources as unresolved when
$F_{\rm PSF} > 0.985\,F_{\rm CModel}$ in the reference band. \footnote{Using Rubin DP1, \citet{2026A&A...709A..79G}
show that the discriminatory power of
\texttt{refExtendedness} decreases toward faint magnitudes,
where multiband photometry improves star and galaxy separation.} We independently assess the reliability of this compactness criterion using higher resolution \textit{Roman} imaging
in Section~\ref{sec:res:roman} and as seen in Figure \ref{fig:stamps}.

To quantify the false positive rate from ordinary galaxies, we apply the same fitting pipeline to mock Rubin observations generated with \texttt{synthesizer} from the ASTRID cosmological hydrodynamical simulation ($0.5 \le z \le 1.0$), including only stellar emission and dust attenuation (an overview of the construction of these simulated images is in Appendix~\ref{app:mock}). We discuss the results from this test in Section~\ref{sec:res:astrid}.

\section{Results}
\label{sec:results}
\subsection{Candidates and Raw Number Densities}
\label{sec:res:density}
The final high-latitude footprint comprises 37 complete tracts at
$|b| > 30^\circ$, spanning $76.1~\mathrm{deg}^2$ and containing
$\sim 3$ million parent sources. Of these, \LRDNFit{} satisfy our
selection criteria (Equation~\ref{eq:selection}) within
$0.45 \le z_{\rm LRD} < 1.05$, and \LRDNCompact{} of them are compact.
From the compact candidates we remove \LRDNGaiaCompact{} within $1''$
of a Gaia DR4 astrometric star and a further \LRDNPixels{} with
interpolated or no-data pixels in their $r$- or $i$-band footprints,
leaving \LRDNCore{} candidates in the sample.
Figure~\ref{fig:stamps} shows ten representative candidates with overlapping Roman imaging.

Most candidates lie beyond the Gaia detection
limit ($G \lesssim 21$; \citealt{gaiacollaboration2026gaiadatarelease4}),
limiting the effectiveness of astrometric stellar rejection at
these magnitudes. We visually inspect every
candidate and find that several faint sources near bright
neighbors are difficult to distinguish in Rubin imaging despite
statistically significant photometric detections. However, as
illustrated in the bottom row of Figure~\ref{fig:stamps},
higher-resolution Roman imaging can reveal distinct astrophysical
counterparts at these positions. Visual rejection based solely
on Rubin imaging may therefore exclude genuine faint sources.
To preserve a reproducible selection function, we apply no
additional visual rejection criteria, although residual blending
may bias the measured photometry and consequently the template
classifications. Robust number density estimates will require
further candidate vetting through visual inspection of imaging or a validated automated classifier.

We measure the searched area on an equal area grid of $1'$ cells. Each cell is weighted by two fractions: 1) the fraction of sources with $\mathrm{S/N} \ge 10$ in $r$, $i$, or $z$ that are measured in all six bands, and 2) the fraction of $18 \le i < 20$ sources without a saturated or interpolated central pixel. Summing the weighted cells within each tract's boundaries gives $1{,}447~\mathrm{deg}^2$ over the 1,109 tracts and $76.1~\mathrm{deg}^2$ in the final footprint, compared with $81.3~\mathrm{deg}^2$ of geometric tract area. 

We cross match a subset of the candidates (\LRDNChecked{} of 320)
against spectroscopic \citep[DESI DR1, SDSS DR17;][]{desi_dr1, 2022ApJS..259...35A},
quasar \citep[Milliquas, V\'eron-Cetty \& V\'eron, Gaia DR3 QSO candidates;][]{Milliquas, 2010A&A...518A..10V, 2023A&A...674A..41G},
X-ray \citep[5XMM-DR15, CSC~2.2, eRASS1, LSXPS;][]{2020A&A...641A.136W, 2024ApJS..274...22E, 2024A&A...682A..34M, 2023MNRAS.518..174E},
radio \citep[FIRST, NVSS;][]{1995ApJ...450..559B, 2015ApJ...801...26H, 1998AJ....115.1693C},
and infrared \citep[AllWISE, CatWISE2020, 2MASS, VHS;][]{2010AJ....140.1868W, 2013wise.rept....1C, 2021ApJS..253....8M, 2006AJ....131.1163S, 2013Msngr.154...35M}
catalogs, as well as SIMBAD \citep{2000A&AS..143....9W}.
The remaining \LRDNGaiaOnly{} candidates are cross-matched
against Gaia DR4 alone. Among the \LRDNChecked{} candidates
with full multiwavelength cross-matching, none is a cataloged
AGN, quasar, or X-ray source, and none has a DESI or SDSS
spectrum. Only \LRDNMatched{} (\LRDMatchPct{}\%) have
counterparts beyond simple infrared detections: nine faint
galaxies identified by SIMBAD in COSMOS, three sources with
AGN-like mid-infrared colors
\citep[$W1-W2>0.8$~mag, Vega;][]{2012ApJ...753...30S},
and one radio counterpart that is not radio-loud.

The limited overlap is expected given the faintness of our
candidates relative to the depths of existing spectroscopic and
AGN catalogs and with the limited SDSS coverage of our
footprint. While these cross-matches indicate that the vast
majority of candidates are previously uncataloged in the surveys
considered here, they provide little constraint on the purity of
our selection. Establishing the latter requires spectroscopic
follow-up (described in Section~\ref{sec:disc:followup}).

Given the uncertainties in individual photometric redshifts
(See Appendix~\ref{app:redshifts}), we adopt a volume averaged
comoving number density across $0.45 \le z < 1.05$ as our primary
measurement. We divide the number of candidates
by the comoving volume subtended by $76.1~\mathrm{deg}^2$ over
this redshift interval. This yields a comoving candidate number density of
$\LRDDensityTotal{} \times 10^{-6}~\mathrm{cMpc^{-3}}$ (for the $\Delta \chi^2 > 9$ sample), prior to corrections for selection incompleteness and contamination. 

\begin{figure*}[!t]
    \centering
    \includegraphics[width=\linewidth]{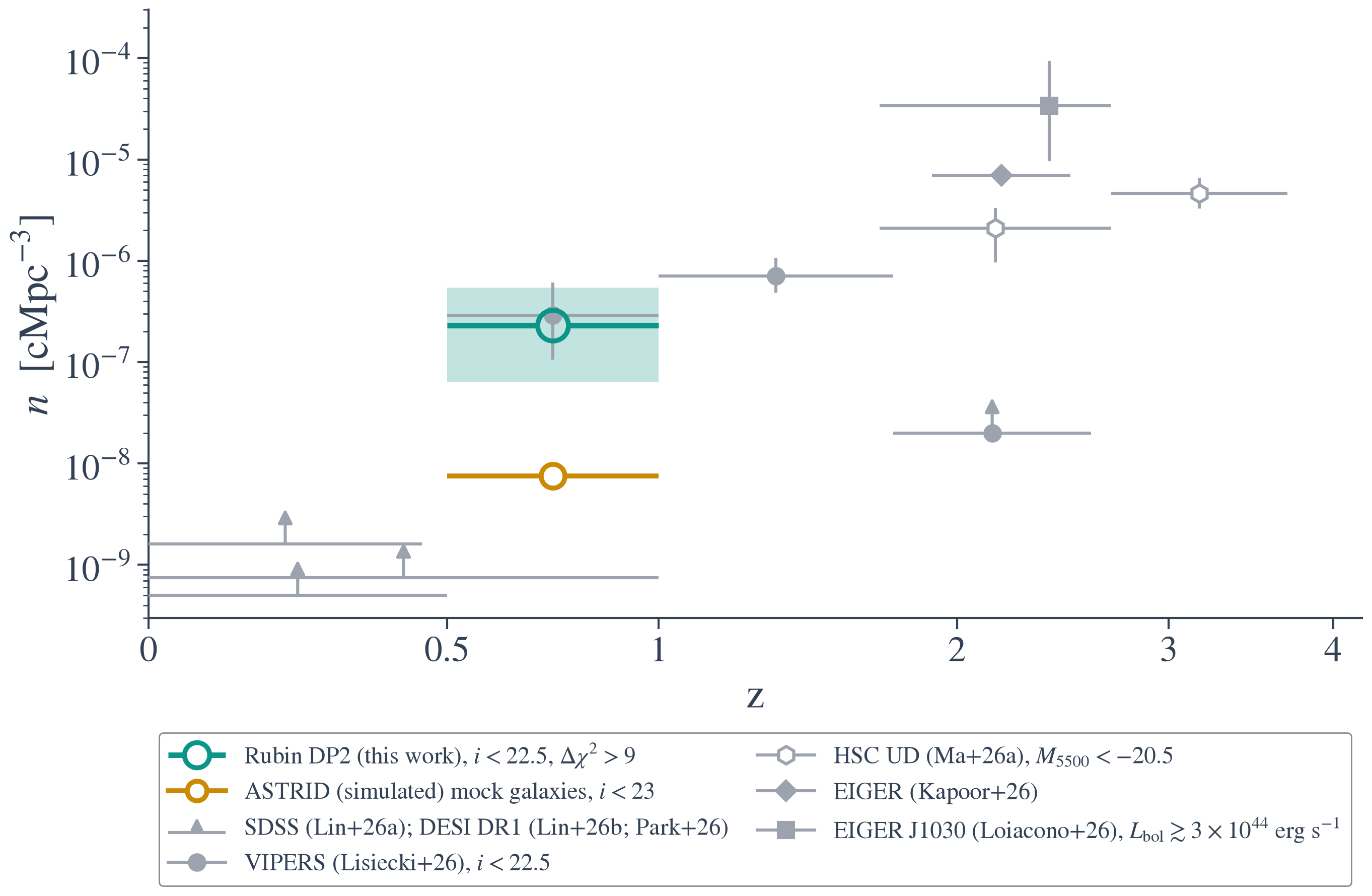}
\caption{Comoving number density of LRDs as a function of redshift.
    The open teal circle shows the preliminary number density of
    our high-latitude candidates with $i < 22.5$~mag and
    $\Delta\chi^2 > 9$ at $0.5 \leq z < 1.0$ in the
    $76.1~\mathrm{deg}^2$ Rubin DP2 footprint, uncorrected for
    completeness and contamination. The shaded region spans the densities obtained with $\Delta\chi^2$ thresholds from 3 (top) to 25 (bottom) at the same magnitude limit and is\textit{ not a confidence interval}. The open gold circle shows the number density of ordinary galaxies in mock Rubin observations of ASTRID that pass our selection at $i < 23$~mag (two galaxies); none pass at $i < 22.5$~mag, which serves as a validation check. Gray symbols show published measurements as reported, from SDSS and DESI DR1
    \citep{2025arXiv250710659L, lin2026lrds2lowredshiftlittlered, park2026newsamplelittlered},
    VIPERS \citep{2026arXiv260910319L}, HSC \citep{2026ApJ..1000...59M}
    and EIGER \citep{kapoor2026littlereddotsz2, 2026arXiv260630253L}.
    Filled symbols are spectroscopic and open symbols photometric.
    Arrows indicate lower limits, and horizontal bars indicate the
    redshift intervals probed. Our preliminary number density is
    consistent with the spectroscopic VIPERS estimate at the same
    magnitude limit. All of these samples differ in depth, selection criteria, completeness, contamination
    treatment, so they are not directly comparable across redshift.}
    \label{fig:density}
\end{figure*}
Figure~\ref{fig:density} compares these densities with published low-$z$ values. The raw density over $0.45 \le z < 1.05$, $\LRDDensityTotal{} \times 10^{-6}~\mathrm{cMpc^{-3}}$, is roughly \LRDVIPERSFactor{} times larger than the VIPERS density of $2.9^{+3.0}_{-1.8} \times 10^{-7}~\mathrm{cMpc^{-3}}$ at $0.5 < z < 1.0$ \citep{2026arXiv260910319L} and about \LRDDESIOrders{} orders of magnitude above the DESI lower limits of $\sim 10^{-9}~\mathrm{cMpc^{-3}}$ \citep{lin2026lrds2lowredshiftlittlered, park2026newsamplelittlered}. These measurements are not directly comparable. VIPERS selects broad-line sources spectroscopically at $i < 22.5$ (based on two objects at these redshifts), whereas most of our candidates are fainter, and DESI spectroscopy is incomplete. The measurements are mutually consistent but span \LRDDESIOrders{} orders of magnitude between spectroscopic lower limits and our photometric number density, further motivating the need for spectroscopic follow-up discussed in Section \ref{sec:disc:followup}.

\subsection{Roman WFI Commissioning Observations}
\label{sec:res:roman}
\begin{figure*}[!t]
    \centering
    \includegraphics[width=\linewidth]{figs/fig_roman_v13f_allroman_selection_catr50raw_mags_forced.png}
\caption{Ten candidates that pass the selection and have Roman F106 imaging, ordered by the half-light radius of their F106 counterpart in the \href{https://roman-pipeline.readthedocs.io/en/latest/}{romancal} catalog (This radius is uncorrected for the PSF; see Section \ref{sec:res:roman} for a comparison to other stars in the images). Rows 4 and 7-10 lie in the final footprint. \textit{Left:} $5'' \times 5''$ Rubin $ugrizy$ and Roman F106 postage stamps with the dereddened AB magnitude in each filter in the top left corner (Rubin: the GAaP fluxes used in the fit; Roman: forced photometry). White circles indicate a radius of $1''$, which corresponds to the Gaussian width of the GAaP aperture. Labels give the catalog half-light radius in proper kpc at $z_{\rm LRD}$. These radii include the PSF and are therefore upper limits on the intrinsic size. \textit{Right:} Rubin (circles) and Roman (squares) photometry overlaid with the best-fitting LRD template (gray). Only Rubin photometry is used in the fits. Each panel indicates the $\Delta\chi^2$ by which the LRD template is preferred over the best-fitting contaminant template. Photometric uncertainties are generally smaller than the plotted symbols. Horizontal bars indicate the filter widths at half maximum.}
    \label{fig:stamps}
\end{figure*}
The first publicly released commissioning observations from the Nancy Grace Roman Space Telescope's Wide Field Instrument \citep[WFI;][]{2024SPIE13092E..0SS} provide an independent test of the compactness of our Rubin-selected LRD candidates. Across the full search area, 41 candidates satisfying the selection have overlapping Roman imaging in F106 or F158, including 26 within our final high-latitude footprint.

We assess source morphology using the ratio of fluxes measured within $0.2''$ and $0.4''$ apertures, normalized to that of stars in the same image. We classify sources with normalized concentrations below 0.85 as resolved and those above or equal to this threshold as consistent with point sources. Of the 41 candidates, 20 have a Roman counterpart within $0.3''$ of the Rubin position with sufficient signal ($\mathrm{S/N} \geq 10$) to measure their morphology. Roman resolves 14 of these (under our adopted concentration criterion), while six remain consistent with point sources. Within the final footprint, nine of the 12 candidates with measurable morphologies are resolved. Of the remaining 21 candidates across the full search area, six are too faint to classify, 11 have their nearest detected counterpart $0.3''$--$1.5''$ from the Rubin position, and four have no $>5\sigma$ detection within $1.5''$.

Figure~\ref{fig:stamps} shows ten candidates with their \href{https://roman-pipeline.readthedocs.io/en/latest/}{romancal} catalogued F106 half-light radii, five of which lie within the final footprint. Although several sources are difficult to identify by eye, particularly in the Rubin $u$-band images, all satisfy $\mathrm{S/N}>3$ in forced GAaP photometry in all six Rubin bands. The higher angular resolution Roman imaging reveals distinct counterparts at the Rubin source positions, even in the vicinity of bright neighboring objects (bottom panel), providing an independent visual check on source identification and deblending in DP2.

The catalogued radii (shown in the figure) agree with our concentration based classifications in all ten cases. The six resolved sources have observed half-light radii of $r_{50} = 1.3$--$3.2$~kpc, while the remaining four have radii consistent with those of stars in the same images ($r_{50} \lesssim 1$~kpc) and may be point like. These measurements include the PSF and therefore represent upper limits on the intrinsic source sizes. Several candidates also exhibit F106 fluxes below those predicted by their best fitting Rubin-only LRD templates. These discrepancies could reflect differences in photometric apertures and blending in Rubin imaging and warrant further investigation.

The PID~1086 observations were obtained prior to final focus and experienced pointing instabilities that can broaden the PSF. Comparing candidates with stars in the same images mitigates these effects. Nevertheless, our results demonstrate that the Rubin compactness criterion admits sources with extended near-infrared emission on kiloparsec scales. The unresolved candidates are consistent with the compact morphologies of high-$z$ LRDs, while extended emission in the resolved candidates may arise from a host galaxy surrounding an unresolved LRD-like nucleus \citep{rinaldi2025dotlrdlikenucleusheart}. Both morphologies are therefore compatible with an LRD interpretation. Given the small sample, incomplete morphological classifications, and uncertainties in the commissioning PSF, we retain all candidates and apply no morphological correction to our number densities.

\section{Discussion}
\subsection{Quantifying Contamination with Mock Observations of the ASTRID Simulation}
\label{sec:res:astrid}
Applying the same selection pipeline to AGN free mock Rubin $ugrizy$ observations of the ASTRID simulation (described in Appendix~\ref{app:mock}) selects \LRDNMock\ (\LRDNMockCompact\ compact and all very dim at $i > 22.5$ mag) of the 2.8 million galaxies passing the $S/N$ threshold. However, none of the ASTRID stellar plus dust mock galaxies brighter than $i = 22.5$ passes our adopted selection. This suggests that the bright Rubin candidates are unlikely to be explained solely by the ordinary stellar populations represented in these mocks, but we note that we do not model strong emission lines in our mock galaxy spectra. 

Most of these galaxies likely pass our selection because photometric noise mimics the characteristic V-shaped SEDs of LRDs. The \LRDNMock\ selected mock galaxies have median stellar mass $10^{9.5}\,M_\odot$, star formation rate $1.2\,M_\odot\,\mathrm{yr}^{-1}$, stellar half mass radius $3.2$\,kpc, and $i = 24.0$. All but one host a black hole, with median total black hole mass $10^{6.6}\,M_\odot$ and median accretion luminosity $L_{\rm bol} = 0.1\,\dot{M}_{\rm BH}c^2 \approx 10^{42.7}\,\mathrm{erg\,s^{-1}}$. Adding the AGN spectra of \citet{lachance2025propertieslittlereddot} at this luminosity did not significantly increase the selected count. Definitively testing whether ASTRID contains true physical LRD analogs at $z < 1$ requires a more accurate AGN emission model (Marcelo et al., in preparation) and including nebular emission. See Appendix \ref{app:mock:astrid} for an explanation of how these mock observations were made.

Comparing both samples in $1''$ GAaP $i$-band magnitudes, the volume weighted ratio of compact mock galaxies to candidates is $0.02$ at $i < 23$, $0.94$ at $23 \le i < 24$, and $4.4$ at $i \ge 24$. This indicates the potential for dim LRDs not included in our raw number densities in Figure \ref{fig:density} to be extremely contaminated by galaxies.

Only two of the \LRDNMockCompact\ compact selected mock galaxies are brighter than $i = 23$ (the brightest has $i = 22.85$), compared with 107 candidates. This is not because ASTRID lacks bright compact galaxies. Each snapshot contains $(0.4$--$1.4)\times10^{5}$ compact galaxies brighter than $i = 22.5$ that pass the $\mathrm{S/N}$ threshold, and none of them is selected. The bright candidates are therefore not explained by ordinary stellar populations as modelled by ASTRID.

\subsection{Published Low-$z$ LRDs}
\label{sec:disc:known}
To test our selection against known objects, we cross-matched our DP2 tracts with 79 published low-$z$ LRD candidates at $0.40 \le z < 1.20$. These are 70 SDSS LRD-like quasars \citep[LoRDs;][]{2026ApJ..1009..220C}, seven \textit{Euclid} Q1 candidates \citep{euclidcollaboration2025euclidquickdatarelease}, one DESI LRD \citep{lin2026lrds2lowredshiftlittlered}, and one VIPERS source \citep{2026arXiv260910319L}. Forty-one are not in our parent sample and do not enter template fitting. This is because 37 lack a measurement in at least one of the six bands (32 of them in $u$), two have no DP2 counterpart within $1''$, one fails the $\mathrm{S/N} \ge 3$ requirement, and one has a flagged center pixel. The remaining 38 are all LoRDs, none of which is selected.

This non selection is expected. LoRDs are broad-line SDSS quasars selected solely by color without a compactness cut, and \citet{2026ApJ..1009..220C} find V-shaped continua in only 244 of 1,295 spectra. Roughly 40\% of those V-shaped LoRDs are resolved, which leads \citet{2026ApJ..1009..220C} to attribute their V shape to host galaxy starlight rather than LRD-like physics. Their criterion permits flat or rising UV continua (six of the seven overlapping V-shaped LoRDs have $\beta_{\rm UV} > -0.2$). Their non detection in our sample thus demonstrates that our templates likely exclude host dominated quasars but do not allow us to test compact LRD recovery.

The sole confirmed compact LRD in the footprint, DESI LRD J212725.88$-$044808.92 \citep[$z = 0.584$;][]{lin2026lrds2lowredshiftlittlered}, falls at the edge of DP2 $u$-band coverage and lacks a $u$ measurement, but it is detected at $\mathrm{S/N} > 10$ in $grizy$. Fitted across those five bands, it is well matched by an LRD template and would be selected with $\Delta\chi^2 = 13.0$ ($11.6$ at its spectroscopic redshift). Our templates therefore recover a confirmed compact low-$z$ LRD in the footprint. It is missed solely due to the six band requirement.

\subsection{Prospects for Follow-Up}
\label{sec:disc:followup}
High-resolution imaging and spectroscopy will help establish whether these candidates are true low-$z$ LRDs, false positives, or even some evolutionary variant of LRDs at low-$z$. Overlapping Roman observations from the High-Latitude Wide-Area Survey will test whether Rubin-compact sources remain unresolved in F158 (Wide tier), while the Medium and Deep tiers, which include grism spectroscopy, will constrain the continuum redward of the Balmer break and search for extended hosts. 

Ultimately, spectroscopy is required to identify the defining broad Balmer lines and other spectral features of LRDs \citep{labbe2024unambiguousagnbalmerbreak, 2024ApJ...963..129M, rusakov2025jwstslittlereddots}. Photometry and existing redshift catalogs cannot yet establish our sample's purity (discussed in Appendix \ref{app:redshifts} and Section \ref{sec:disc:known}). The sample is well suited for immediate spectroscopic follow-up. The distribution of its $u$, $r$, and $y$ magnitudes is shown in Figure~\ref{fig:mags} in Appendix \ref{app:mags}. The bright subset is readily accessible to multi-object spectrographs on 4-8\,m class telescopes\footnote{Preliminary observations of Rubin DP1 candidates with WiFeS on the ANU 2.3\,m telescope did not detect sufficient S/N for spectral classification.}. From space, the Roman grism ($z \gtrsim 0.5$) will cover H$\alpha$ wherever its surveys overlap our footprint (explored in \citet{euclidcollaboration2025euclidquickdatarelease}). We recommend prioritizing high-$\Delta\chi^2$ candidates in high-$|b|$ tracts to minimize noise and stellar contamination. Even a modest spectroscopic subsample spanning a range of $\Delta\chi^2$ and apparent magnitudes would provide valuable empirical constraints on our selection purity. A complementary subsample spanning magnitude, $\Delta\chi^2$, and morphology is needed to estimate selection purity across the catalog. Together with injection recovery tests and improved redshift calibration, these observations would enable a more robust abundance measurement of LRD-like sources at $z<1$, which we save for future studies.

Finally, multi-year LSST light curves will provide a complementary variability test. While the optical variability of high-$z$ LRDs remains debated \citep{burkeTooQuietComfort2025, zhangLittleRedDot2025, 2026arXiv260425991L}, LSST monitoring of our entire sample will cleanly separate strongly variable unobscured quasars from sources showing little variability as is seen in many high-$z$ LRDs. 

\section{Conclusion}
\label{sec:conclusion}

We have conducted the first search for LRDs in Vera C. Rubin Observatory data, complemented by Roman commissioning imaging, fitting the $ugrizy$ photometry of 75.5 million Early DP2 sources (1,109 tracts, $\mathrm{S/N} \ge 3$ in all six bands) over $1{,}447~\mathrm{deg}^2$ of searched sky. Both the Rubin Early DP2 and the Roman WFI data used here were taken during commissioning and science validation, while instrument performance, calibration, and processing pipelines were still being characterized. Our results are therefore preliminary, and future data releases will test the robustness of our candidate selection, morphological classifications, and raw number densities. These early data nevertheless demonstrate how Rubin and Roman together can identify rare extragalactic populations over wide areas of the sky. Our main results are:
\begin{enumerate}
\item \textbf{First Rubin DP2 LRD Candidates:} In 37 complete tracts at $|b| > 30^\circ$ ($76.1~\mathrm{deg}^2$), \LRDNCore{} compact candidates at $0.45 \le z_{\rm LRD} < 1.05$ remain after removing Gaia DR4 stars and sources with flagged pixels, a raw number density of $\lesssim 10^{-6}~\mathrm{cMpc^{-3}}$, roughly \LRDDESIOrders{} orders of magnitude above the DESI spectroscopic lower limits \citep{lin2026lrds2lowredshiftlittlered, park2026newsamplelittlered}. At the depth and redshift of VIPERS ($i < 22.5$, $0.5 \le z < 1.0$), \LRDNBright{} of them give $(\LRDDensityBright^{+\LRDDensityBrightErrUp}_{-\LRDDensityBrightErrLo}) \times 10^{-7}~\mathrm{cMpc^{-3}}$, consistent with the spectroscopic VIPERS density, which rests on two objects \citep{2026arXiv260910319L}. Selection thresholds from $\Delta\chi^2 > 25$ to $\Delta\chi^2 > 3$ (adopted throughout this work: $\Delta\chi^2 > 9$) change this density from $\LRDBrightDensityDchiTwentyFive{}$ to $\LRDBrightDensityDchiThree{} \times 10^{-7}~\mathrm{cMpc^{-3}}$, and the VIPERS value lies within this range. None of these densities is corrected for completeness or for contamination by non-LRDs that pass the selection. However, we find that none of the ASTRID mock galaxies are selected for LRDs at $i < 22.5$, validating our selection method against contaminants.
\item \textbf{Roman WFI commissioning observations:}
Of 41 Rubin-compact candidates with overlapping Roman imaging, 20 have measurable morphologies, of which roughly 14 are resolved and six remain consistent with point sources. The resolved sources with catalogued half-light radii span $1.3$--$3.2$~kpc. These observations demonstrate the importance of higher-resolution imaging for identifying extended emission among photometrically selected low-$z$ LRD candidates, and the much needed synergy between Rubin and Roman to accurately identify lower-$z$ LRD candidates.
  
\end{enumerate}

Our results demonstrate the power of combining Rubin's  wide-area discovery capabilities with Roman's angular  resolution to identify and characterize rare LRD-like  sources at low-$z$. Comparisons with ASTRID provide a  first assessment of contamination from ordinary stellar  populations, while tests against known LRDs and  spectroscopic redshifts highlight key limitations in  completeness. Our catalog provides a foundation for spectroscopic follow-up, and ultimately, for determining 
whether the physical conditions that give rise to LRDs 
in the early Universe persist to the present day.

\begin{acknowledgments}
We are deeply grateful to the many scientists, engineers, and staff who built both the Vera C. Rubin Observatory and the Nancy Grace Roman Space Telescope. This work would not be possible without their years of dedication.

The full LRD candidate catalog, including the corresponding Rubin DP2 object identifiers, is available upon request to SM by researchers with Rubin data rights. Researchers without Rubin data rights can \textit{still} request target lists of up to 1{,}000 objects for follow-up observations. This is in accordance with the rules of the \href{https://rubinobservatory.org/for-scientists/data-policy}{Rubin Data Policy}. 

SM thanks Ivo Labb\'e and David Setton for discussions and suggesting the
approach that ultimately formed the basis of the Rubin LRD
selection method presented in this work. SM thanks Rachel Webster, Neelesh
Amrutha, Sruthi Suresh, and Christopher Onken for assistance
with early efforts to obtain spectroscopic follow-up
observations of these candidates. SM also thanks Josephine Baggen, Kristen Dage, Vasily Kokorev, Thomas Harvey, Claire-Alice Hébert, Arianna Long, Rachel Mandelbaum, Philip LaDuca, Leonel
Medina-Varela and members of the AGNSC
Classification Subgroup for helpful discussions throughout
this project. SM used Claude Fable 5.2 (Anthropic) to assist with code and manuscript editing. SM reviewed all changes
suggested by Claude line by line.

SM is supported by a McWilliams Fellowship at Carnegie Mellon
University. This research was supported in part by the Australian
Research Council through a Discovery Early Career Researcher
Award (DECRA, project DE230101069). This work made use of the
Vera computing cluster at the Pittsburgh Supercomputing Center
(PSC).

This work is based in part on observations made with the NASA
Nancy Grace Roman Space Telescope. Roman is supported by NASA's
Science Mission Directorate. The data were obtained from the
Mikulski Archive for Space Telescopes at the Space Telescope
Science Institute, which is operated by the Association of
Universities for Research in Astronomy, Inc., under NASA contract
NAS5-26555 for Roman. These observations are associated with
Roman commissioning programs 1049, 1086, and 1020. 

This work was supported in part by the U.S. National Science
Foundation (NSF) under Cooperative Agreements AST-1258333
and AST-2241526 and Cooperative Support Agreements AST-1202910
and 2211468, administered by the Association of Universities
for Research in Astronomy (AURA), and by the U.S. Department
of Energy (DOE) through Contract No.~DE-AC02-76SF00515
with SLAC National Accelerator Laboratory, operated by
Stanford University. Rubin Observatory also receives support
through private contributions, university grants, and in-kind
contributions from LSST-DA Institutional Members.

This work makes use of proprietary Legacy Survey of Space
and Time (LSST) data from Rubin Observatory and complies
with its data rights and access policies. All authors meet
the co-authorship requirements applicable to proprietary
LSST data.

This research made use of data and services provided
through the Rubin Science Platform at NSF-DOE Vera C. Rubin
Observatory, jointly supported by the NSF and the DOE
Office of Science.

We acknowledge that Cerro Pach\'on, home to the Vera C. Rubin
Observatory, lies within the ancestral territory of the Diaguita and Chango people. We recognize the longstanding astronomical traditions
of the Indigenous peoples of this region, who observed these
skies long before the establishment of modern observatories.

\end{acknowledgments}
\bibliography{main}
\bibliographystyle{aasjournalv7}

\begin{appendix}

\section{Detailed Rubin Data Selection and Cleaning}
\label{app:rubin_data}

\subsection{Tract Selection} Early DP2 has an extremely non-uniform depth and band coverage across its footprint\footnote{See here for a \href{https://ztq1996.github.io/data/rsp_dp2_footprint.html}{DP2 footprint viewer}.}. We restrict the LRD search to tracts that satisfy two conditions: 1) each of the six bands has a deep coadd in at least one patch of the tract (the six band requirement itself is applied object by object), and 2) their objects have RAIL photometric redshifts as discussed below. Within these tracts, an object enters the parent sample if its $1''$ GAaP flux has $\mathrm{S/N} \ge 3$ in each of the six bands, it has finite positive flux uncertainties and finite $E(B-V)$, it lies at $|b| \ge 5^\circ$, and neither \texttt{pixelFlags\_saturatedCenter} nor \texttt{pixelFlags\_interpolatedCenter} is set in any band. These center pixel flags remove $11\%$ of S/N passing sources, and their sky area is subtracted from the survey footprint. The parent sample has no other pixel flag cut and no bright/faint magnitude limit and holds approximately 75.5 million sources. Candidates with flagged pixels in their $r$- or $i$-band footprint (\texttt{<band>\_pixelFlags\_interpolated} or \texttt{<band>\_pixelFlags\_nodata} where band $= r$ or $i$) are removed after the fit.

We use GAaP fluxes (\texttt{<band>\_gaap1p0Flux}) to measure colors across the six Rubin bands. GAaP accounts for the PSF in each band so that all six fluxes correspond to the same Gaussian aperture on the intrinsic source. $1.0''$ remains small enough to limit sky noise and light from neighbors while covering the PSF in every band. This yields 1,109 tracts, of which 1,014 contain at least one source passing our photometric requirements ($\sim 1{,}447~\mathrm{deg}^2$). Although DP2 contains imaging over a much larger area in at least one band, restricting to six band tracts improves uniformity while remaining substantially larger than previous searches for lower-redshift LRD analogs (as seen in Figure~\ref{fig:LSST_tracts}).

Depth varies from tract to tract. Over the 1,109 tracts, the median $5\sigma$ depths (estimated from the mean $1''$ GAaP flux uncertainty of objects with $\mathrm{S/N}_i > 3$ in each tract before dereddening) are $u = 23.9$, $g = 24.7$, $r = 24.4$, $i = 24.0$, $z = 23.4$, and $y = 22.3~\mathrm{mag}$. The $y$ band is the shallowest and limits detection of the rest-optical continuum, while the $u$ band is most often missing altogether. We search all 1,109 tracts for the candidate catalog, whereas the number densities reported in Section~\ref{sec:results} are computed solely in the 37 complete tracts ($\sim 76.1~\mathrm{deg}^2$) at $|b| > 30^\circ$ to avoid Milky Way stellar contamination.

\subsection{Dust Dereddening} We exclude objects at Galactic latitude $|b| < 5^\circ$, where the Galactic dust map is unreliable \citep{1998ApJ...500..525S, 2011ApJ...737..103S}. We correct for Milky Way foreground extinction using the dust map of \citet{1998ApJ...500..525S} (SFD98) provided by the \texttt{ebv} column of the DP2 Object catalog. The flux of each object in band $x$ is corrected by $A_x~[\mathrm{mag}] = R_x \times E(B-V)$, where $R_x$ is the LSST bandpass coefficient from Table~6 of \citet{2011ApJ...737..103S} (SF11) for $R_V = 3.1$ ($R_u = 4.145$, $R_g = 3.237$, $R_r = 2.273$, $R_i = 1.684$, $R_z = 1.323$, $R_y = 1.088$). These coefficients include the SF11 recalibration derived from SDSS stellar spectra and are applied directly to the original SFD98 $E(B-V)$ values. Flux uncertainties are scaled by the same factors. The S/N requirement is applied prior to dereddening, and the median $E(B-V)$ of the parent sample is $0.14~\mathrm{mag}$.

\subsection{DP2 Photometric Offsets}
To place the observed DP2 photometry onto the AB system, we apply the absolute calibration offsets derived from observations of the HST CALSPEC standard star C26202, as reported in the DP2 documentation\footnote{\url{https://dp2.lsst.io/overview/known_issues.html\#absolute-calibration-ab-offsets}}. We adopt $m_{\rm AB} = m_{\rm obs} - m_{\rm offset}$, where $m_{\rm offset} = (0.071, 0.023, 0.001, -0.011, -0.001, -0.002)$~mag in $ugrizy$, respectively. We scale the flux uncertainties by the same multiplicative
factors as the fluxes such that it preserves the S/N of each measurement.

\subsection{Redshifts} We adopt photometric redshifts from the LSDB RAIL products \citep{RAIL_2026, RAIL_DP1, osti_3484518}, which implement a suite of machine-learning and template fitting estimators (i.e., FlexZBoost, TPZ, $k$NN, BPZ, DNF, and GPz) derived from dereddened GAaP photometry. In DP2, RAIL redshifts are available across 1,391 recommended tracts with separate models trained for four-band and six band photometry \citep{osti_3484518}. We restrict our analysis to the 1,109 tracts meeting our six band coverage requirement.

We adopt FlexZBoost, an implementation of the conditional density estimator FlexCode \citep{izbicki2017convertinghighdimensionalregressionhighdimensional}. FlexZBoost expands the redshift probability distribution $p(z|\mathbf{x})$ given photometry $\mathbf{x}$ as a sum of orthonormal basis functions whose coefficients are estimated via gradient-boosted decision trees trained on reference galaxies. Among the six Rubin estimators, FlexZBoost achieves the smallest scatter relative to reference redshifts ($\sigma_{\rm NMAD} = 0.033$ for six band photometry \citep{osti_3484518}). To account for photo-$z$ uncertainties, each source's redshift is allowed to vary across the central 95\% interval of its $p(z|\mathbf{x})$. Because RAIL was trained on galaxies with identified quasars excluded, we evaluate its reliability on AGN and low-$z$ LRD-like quasars in Appendix~\ref{app:redshifts}.

\subsection{Are the RAIL redshifts reliable for LRDs?}
\label{app:redshifts}
The selection only considers LRD models at redshifts inside the central 95\% interval of each object's FlexZBoost $p(z|\mathbf{x})$. The pipeline relies on that interval containing the true redshift. The RAIL models were trained and validated on galaxies with identified quasars excluded \citep{osti_3484518}. Only one spectroscopically confirmed compact LRD lies in the DP2 footprint, the DESI-selected object of \citet{lin2026lrds2lowredshiftlittlered}. It has no $u$-band measurement and is therefore not in our parent sample. Its FlexZBoost redshift comes from the RAIL model for incomplete photometry. Its $z_{\rm spec} = 0.584$ lies inside the 95\% interval (0.47--2.89) and outside the 68\% interval (0.65--0.88). One object cannot measure how often the error interval on the FlexZBoost redshift holds. Thus, we also test the intervals on published low-$z$ LRD-like quasars and spectroscopically confirmed quasars.

\begin{figure*}[t]
        \centering
        \includegraphics[width=\linewidth]{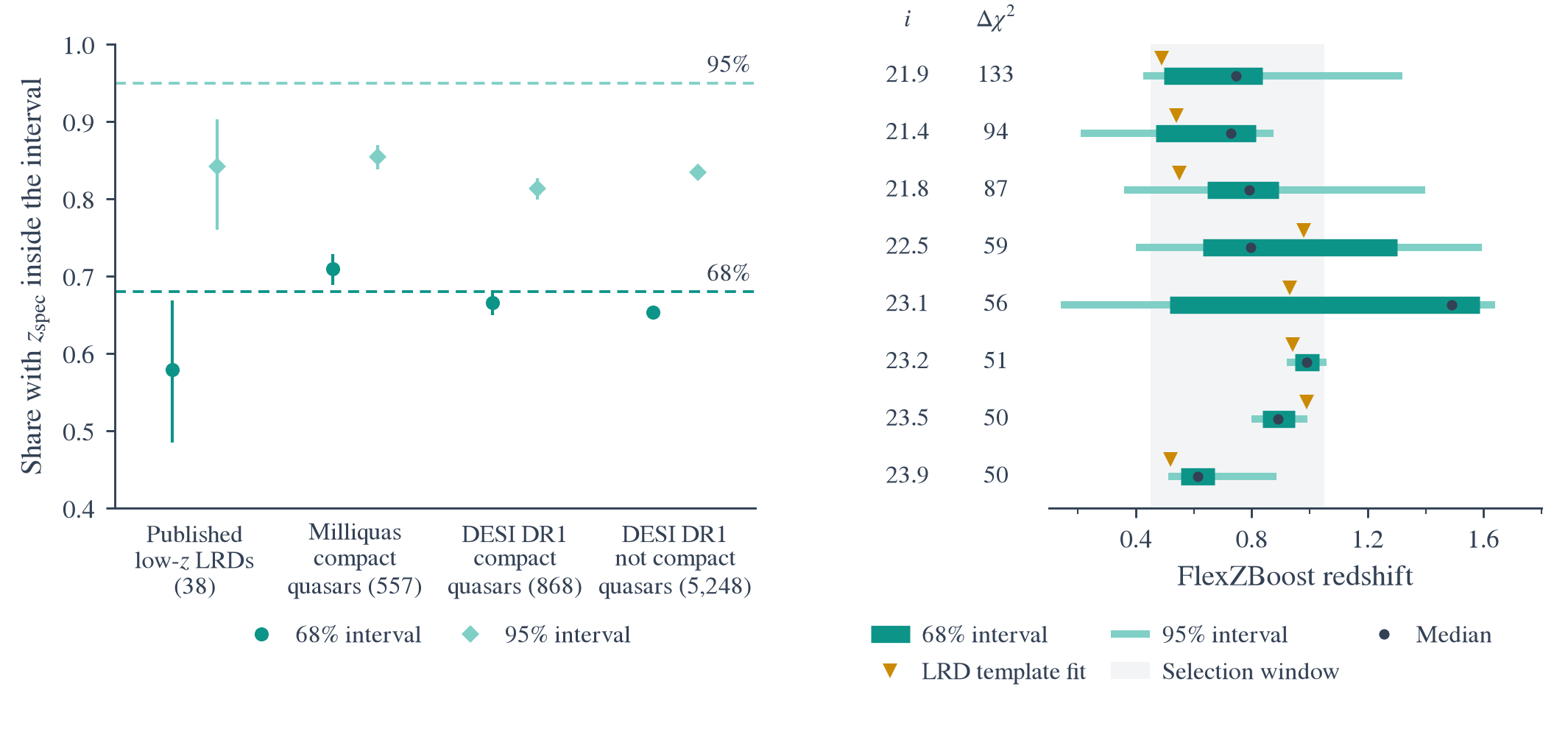}
    \caption{
    Left: Share of spectroscopic sources whose $z_{\rm spec}$ lies inside the central 68\% (dark circles) and 95\% (light diamonds) intervals of their FlexZBoost $p(z|\mathbf{x})$, for 38 LRD-like SDSS quasars of \citet{2026ApJ..1009..220C} in our parent sample and for spectroscopically confirmed Milliquas and DESI DR1 quasars at $0.30 < z_{\rm spec} < 1.10$, split into compact and non-compact sources. Sample sizes are given in parentheses. Dashed lines mark the nominal coverage. Right: FlexZBoost redshift summaries for the eight candidates with the largest $\Delta\chi^2$. Thick dark and thin light bars show the central 68\% and 95\% intervals, respectively, circles show the median of $p(z|\mathbf{x})$, and gold triangles the redshift of the best-fitting LRD template, which is restricted to the 95\% interval. Shading marks the selection window ($0.45 \le z_{\rm LRD} < 1.05$) explored here. Columns give the dereddened $i$-band magnitude and $\Delta\chi^2$.}
        \label{fig:interval_containment}
\end{figure*}

\textbf{Published low-$z$ LRD-like Objects ---} Thirty-eight of the LRD-like SDSS quasars of \citet{2026ApJ..1009..220C} are in our parent sample. These sources span $0.40 \leq z_{\rm spec} \leq 0.87$, have a median $i$-band magnitude of $20.9$, and all but one are classified as extended in DP2. The 95\% interval contains $z_{\rm spec}$ for 32 of them and the 68\% interval for 22 as seen in Figure~\ref{fig:interval_containment}. Of the six outside the 95\% interval, four have a lower and two have a higher $z_{\rm spec}$. The point estimates have a median offset of $(z_{\rm FlexZBoost} - z_{\rm spec})/(1+z_{\rm spec}) = +0.03$. This is about twice the value for galaxies, and 11 of the 38 (29\%) differ by more than $0.15(1+z_{\rm spec})$. The DESI-selected LRD of \citet{lin2026lrds2lowredshiftlittlered} discussed in Section~\ref{sec:disc:known}, which is not among these 38, behaves in the same way. Its $z_{\rm spec}$ is inside the 95\% interval and outside the 68\% one.

\textbf{Quasars ---} Spectroscopically confirmed quasars at $0.30 < z_{\rm spec} < 1.10$ give the same result with larger samples. The 95\% interval contains $z_{\rm spec}$ for 85\% of 557 compact Milliquas quasars \citep{Milliquas}, and for 81\% of 868 compact and 83\% of 5,248 extended DESI DR1 quasars \citep{desi_dr1}. The 68\% interval contains 71\%, 67\%, and 65\%, respectively. For compact quasars where the 95\% interval fails, $z_{\rm spec}$ lies above it for about four in five, so FlexZBoost places some point-like AGN at too low a redshift.

\textbf{DP2 LRD Candidates ---} Figure~\ref{fig:interval_containment} shows the FlexZBoost summary for eight compact candidates in the final footprint. DP2 reports the mode, the median, and the central 68\% and 95\% intervals of $p(z|\mathbf{x})$ but not the full distribution. For the \LRDNCore{} candidates the median width of the 68\% interval is 0.30 and that of the 95\% interval is 0.73. The redshift of the best LRD template (the one chosen for that object) lies inside the 68\% interval for \LRDNPZInside{} of them (\LRDPZInsidePct{}\%) with a median distance of 0.17 from the FlexZBoost point estimate. The template fit is restricted to the 95\% interval, so the two redshifts are not independent, and this agreement is a consistency check rather than a confirmation.

\textbf{Implications ---} For all four samples the 68\% interval covers close to its nominal fraction, while the 95\% interval covers 81--85\%, so the tails of $p(z|\mathbf{x})$ are too narrow for AGN-like sources. We therefore use the 95\% interval and not a narrower one, and we expect LRDs with AGN-like colors to be missed because no LRD model is tried at its true redshift. It is currently impossible to quantify the containment of compact LRDs at low-$z$, further motivating spectroscopic follow-up of all LRD candidates considered in this work.

\section{Low-$z$ ASTRID Rubin Mock Observations with \texttt{synthesizer}}
\label{app:mock}
To measure how often ordinary galaxies with realistic ages, dust, and star formation histories are misclassified as LRDs, we mock observe every ASTRID galaxy at $0.5 \le z \le 1.0$ in Rubin $ugrizy$, add Gaussian noise at the median DP2 depth of the final footprint, and pass the catalog through the selection pipeline of Section~\ref{sec:obs:methods}. The baseline mock includes stellar emission and dust only. Physical lower-$z$ LRD analogs in ASTRID and other simulations will be explored in future work (Marcelo et al., in prep).

\subsection{The ASTRID Simulation}
\label{app:mock:astrid}
ASTRID \citep{Bird_2022, Ni_2022} is a cosmological hydrodynamical simulation run with MP-Gadget to $z = 0$ \citep{2026ApJ...999...41Z} in a $250\,h^{-1}\,\mathrm{cMpc}$ box with $2 \times 5500^{3}$ particles. Dark matter particles are $9.96 \times 10^{6}\,M_\odot$, gas particles are $1.87 \times 10^{6}\,M_\odot$, and star particles are $4.7 \times 10^{5}\,M_\odot$ with a gravitational softening length of $1.5\,h^{-1}\,\mathrm{ckpc}$ ($1.1$--$1.5$ physical kpc over our redshift range). Black holes are seeded with $3 \times 10^{4}$--$3 \times 10^{5}\,h^{-1}M_\odot$ in halos above $5 \times 10^{9}\,h^{-1}M_\odot$ with stellar masses above $2 \times 10^{6}\,h^{-1}M_\odot$. Although the mock photometry omits emission from accreting black holes, the simulation includes their impact on host galaxies via subgrid AGN feedback.

We use six snapshots spanning $z = 0.5$--$1.0$ (the first at $z = 0.497$) on which the Rubin redshift bins are centered, treating each as an independent volume of $5.03 \times 10^{7}~\mathrm{cMpc}^{3}$. Mock ASTRID number densities are snapshot counts divided by this volume. Galaxies are SUBFIND subhalos with $\ge 1$ star particle (19.8 million at $z = 0.5$ to 23.7 million at $z = 1.0$). The six band $\mathrm{S/N} \ge 3$ threshold sets the effective mass limit. At $z = 0.9$, passing galaxies have a median current stellar mass of $10^{9.9}\,M_\odot$, with $99\%$ above $1.5 \times 10^{9}\,M_\odot$ ($\sim 6{,}000$ star particles).

\subsection{Mock Observations with \texttt{synthesizer}}
\label{app:mock:phot}
Following \citet{hafezianzadeh2026galaxyluminosityfunctionsastrid}, we compute mock LSST stellar photometry with \texttt{synthesizer} \citep{lovell2025synthesizersoftwarepackagesynthetic, roper2025synthesizersyntheticobservablesmodern}. Each star particle is assigned an FSPS simple stellar population spectrum \citep{2009ApJ...699..486C} for its age and metallicity, scaled by current mass, without nebular continuum or emission lines. Per-particle dust attenuation uses line-of-sight metal surface densities and follows the same prescription as \citet{hafezianzadeh2026galaxyluminosityfunctionsastrid}. We sum the attenuated spectra of bound star particles inside radius $2\,r_{1/2,\star}$ (where $r_{1/2,\star}$ is the 3D stellar half-mass radius), redshift them to the snapshot redshift, and integrate through the Rubin $ugrizy$ filters. 

\textbf{Photometric noise ---} Each mock galaxy receives Gaussian noise with one fixed uncertainty per band, the same for every galaxy. Each uncertainty is the median $1''$ GAaP flux uncertainty, after the DP2 AB offsets and on the dereddened flux scale, of DP2 objects with $\mathrm{S/N}_i < 30$ in the 37 tracts of the final footprint. This is 193, 85, 99, 107, 203, and 642\,nJy in $u$, $g$, $r$, $i$, $z$, and $y$, respectively. Future work should incorporate a more realistic noise model since here the noise does not depend on source brightness or position, and the catalog uncertainties are not rescaled.

\begin{figure*}
    \centering
    \includegraphics[width=0.8\linewidth]{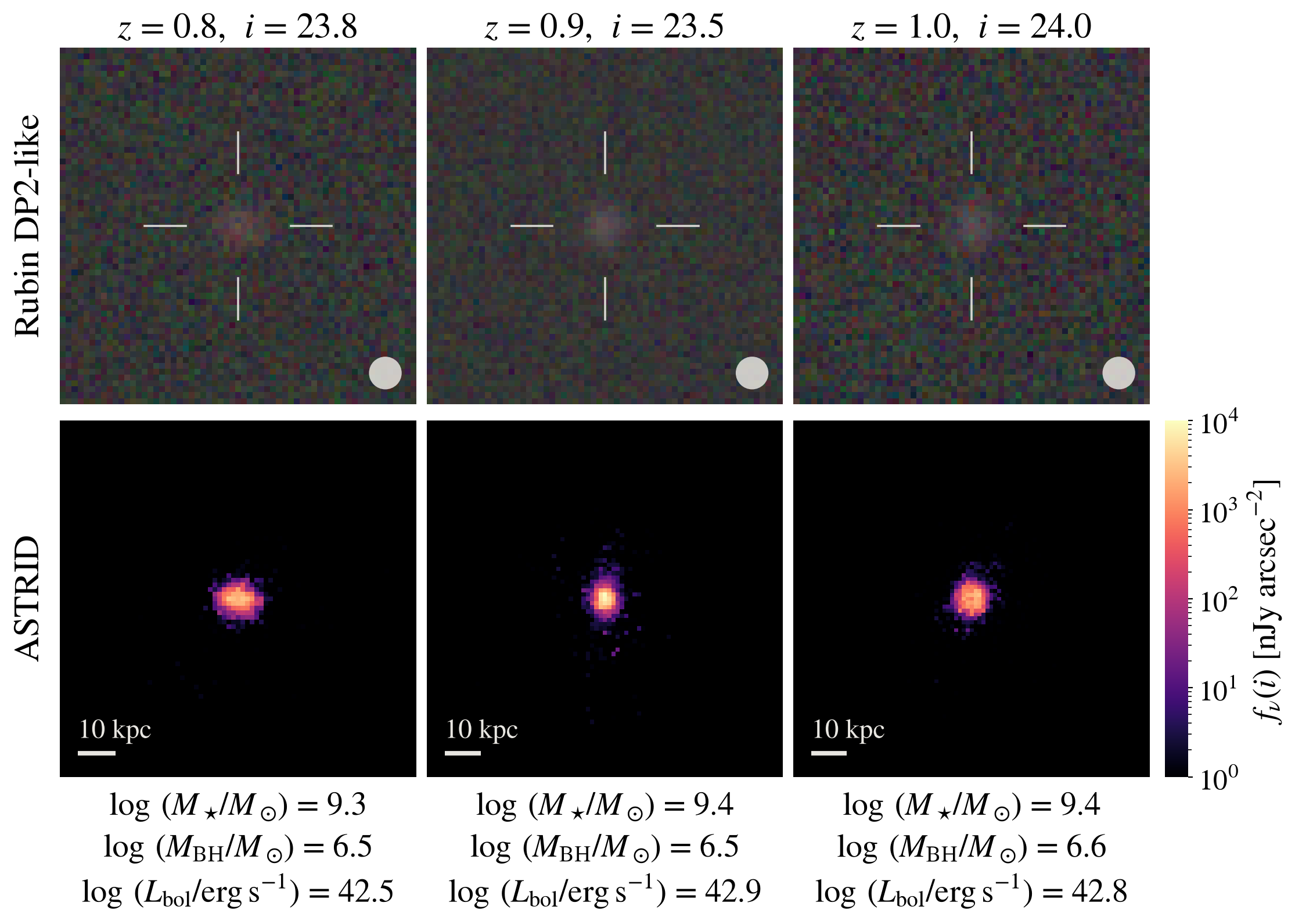}
\caption{Three ASTRID mock galaxies that pass the selection as Rubin would see them (top) and in the simulation (bottom) in $12.2''$ fields. All three are fainter than the $i < 23$~mag limit adopted for ASTRID in Figure~\ref{fig:density}. At each redshift, we show the galaxy closest to the medians of $\log M_\star$, $\log M_{\rm BH}$, and $\Delta\chi^2$ (\LRDNMockAtEight{} selected at $z = 0.8$). Their $\Delta\chi^2$ values are $9.9$--$12.9$.
    \emph{Top:} $gri$ composites as DP2 would observe them with $0.2''$ pixels, a Gaussian PSF of FWHM $1.1''$ in all three bands (a typical DP2 $i$-band value and the diameter of the \textit{white disc}). The $i$ magnitude above each panel is without noise.
    \emph{Bottom:} The subhalo's star particles binned into pixels of one softening length ($1.1$--$1.2$\,kpc), with no PSF or noise shown as observed frame $i$-band surface brightness on one logarithmic scale for all three panels. Below each panel are the subhalo's stellar mass, total black hole mass, and accretion luminosity $L_{\rm bol} = 0.1\,\dot{M}_{\rm BH}c^2$.}
    \label{fig:astrid_mock}
\end{figure*}

\textbf{Applying the Rubin Selection ---} The mock galaxy catalog is processed with the exact selection code of Section~\ref{sec:obs:methods}, including the 5\% error floor. Because the mock has no photometric redshifts, each galaxy is fitted at the redshift of its snapshot rather than over a $p(z)$ interval. We classify a mock galaxy as compact if $r_{1/2,\star}$ is smaller than half the Rubin $u$-band PSF FWHM ($0.92''$ \citep{2019ApJ...873..111I}), corresponding to $2.9$--$3.8$ physical kpc. Figure~\ref{fig:astrid_mock} illustrates three typical compact ASTRID mock galaxies that pass our selection.

\section{LRD Candidate Magnitudes}
\label{app:mags}
\begin{figure}
\centering
\includegraphics[width=0.6\columnwidth]{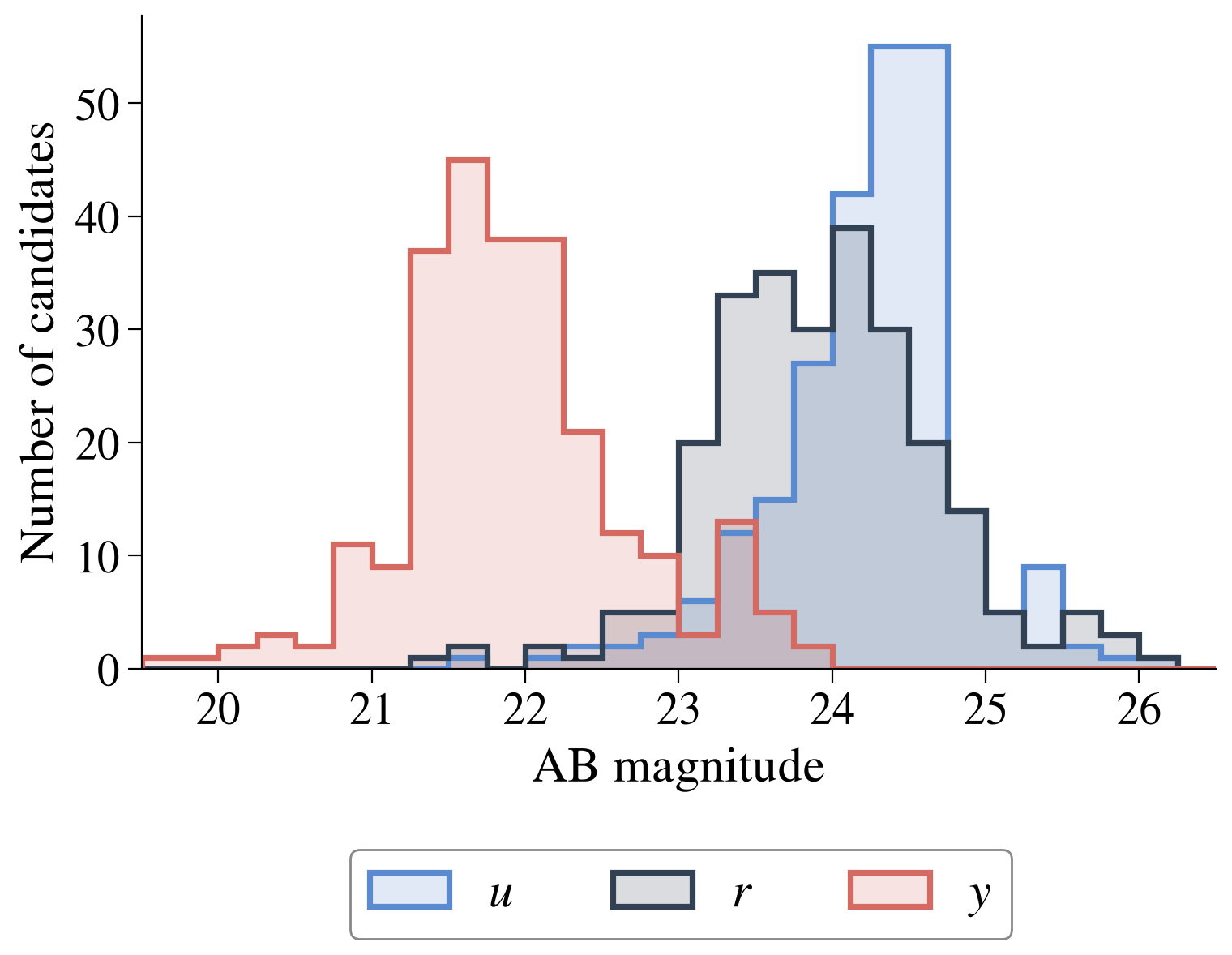}
\caption{Observed $u$, $r$ and $y$ magnitudes of the \LRDNCore{} candidates in the final footprint (GAaP fluxes with the DP2 AB offsets applied as described in Section \ref{app:rubin_data} but are not corrected for Galactic extinction), in bins of 0.25\,mag. At the typical redshift of the candidates, $u$ samples the rest-frame UV, $y$ the rest-frame optical, and $r$ lies near the Balmer break.}
\label{fig:mags}
\end{figure}

Figure~\ref{fig:mags} shows the magnitude distributions of the candidates in three bands for reference for spectroscopic follow up. The median observed magnitudes are $u = 24.4$, $r = 24.0$ and $y = 21.9$. For $\LRDWeakUPct{}\%$ of the candidates $u$ is the band with the lowest S/N (median $\mathrm{S/N}_u = 4.1$), so the faint end of the sample is set mostly by the requirement $\mathrm{S/N} \ge 3$ in $u$. The candidates are much brighter in $y$ than in the bluer bands as the median $y$ magnitude is $2.1$\,mag brighter than the median $r$.
\end{appendix}

\end{document}

%% file: final_numbers.tex
\newcommand{\LRDNBright}{51}
\newcommand{\LRDDensityBright}{2.30}               
\newcommand{\LRDDensityBrightErrUp}{0.37}          
\newcommand{\LRDDensityBrightErrLo}{0.32}

\newcommand{\LRDBrightDensityDchiTwentyFive}{0.63} 
\newcommand{\LRDBrightDensityDchiThree}{5.4}       

\newcommand{\LRDDchiEightChangePct}{18}   
\newcommand{\LRDDchiTenChangePct}{13}     

\newcommand{\LRDNWide}{5{,}814} 
\newcommand{\LRDNCore}{320} 
\newcommand{\LRDNFit}{4{,}746} 
\newcommand{\LRDNCompact}{426} 
\newcommand{\LRDNGaiaCompact}{8} 
\newcommand{\LRDNPixels}{98} 

\newcommand{\LRDDensityTotal}{1.21} 

\newcommand{\LRDVIPERSFactor}{4} 
\newcommand{\LRDDESIOrders}{3} 

\newcommand{\LRDNChecked}{289} 
\newcommand{\LRDNGaiaOnly}{31} 
\newcommand{\LRDNMatched}{13} 
\newcommand{\LRDMatchPct}{4.5} 
\newcommand{\LRDNPZInside}{159} 
\newcommand{\LRDPZInsidePct}{50} 
\newcommand{\LRDWeakUPct}{69} 

\newcommand{\LRDNMock}{492} 
\newcommand{\LRDNMockCompact}{323} 
\newcommand{\LRDNMockAtEight}{1} 